\documentclass[
]{ceurart}

\usepackage{listings}
\usepackage{graphicx}

\begin{document}

% %%
% %% Rights management information.
% %% CC-BY is default license.
\copyrightyear{2026}
\copyrightclause{Copyright for this paper by its authors.
  Use permitted under Creative Commons License Attribution 4.0
  International (CC BY 4.0).}

% %%
% %% This command is for the conference information
% \conference{Woodstock'22: Symposium on the irreproducible science,
%   June 07--11, 2022, Woodstock, NY}

\conference{ICSOB '26: 17th International Conference on Software Business, October 26--28, 2026, Gothenburg, Sweden}

\title{Toward Information-Aware and Verifiable Agentic Systems for Software Engineering}

% \tnotetext[1]{You can use this document as the template for preparing your
%   publication. We recommend using the latest version of the ceurart style.}

\author[1]{Spyridon Alvanakis Apostolou}[%
email=spyalv@chalmers.se,
]
\cormark[1]

\author[1,2]{Jan Bosch}[%
email=jan.bosch@chalmers.se,
]

\author[3]{Helena Holmstr{\"o}m Olsson}[%
email=helena.holmstrom.olsson@mau.se,
]

\address[1]{Department of Computer Science and Engineering,
  Chalmers University of Technology, Gothenburg, Sweden}

\address[2]{Department of Mathematics and Computer Science,
  Eindhoven University of Technology, Eindhoven, The Netherlands}

\address[3]{Department of Computer Science and Media Technology,
  Malm\"o University, Malm\"o, Sweden}

\cortext[1]{Corresponding author.}

\begin{abstract}
Agentic AI offers opportunities to automate activities across the software development life cycle, yet industrial adoption remains at an early stage. A completed systematic literature review of 92 studies and an interview study with 16 practitioners from 12 companies establish the empirical foundation of this PhD research. The findings identify two interdependent dimensions underlying adoption barriers: access to the information needed to perform a task and the ability to verify the resulting work. Building on these findings, an ongoing case study with a Software Center company investigates a generic agentic architecture configured through task descriptions, available information, and assessment criteria. Its initial application is modularization assessment, combining source-based analysis with architectural judgments for which executable verification is insufficient. The research aims to develop methods for operational self-awareness and self-verifiability: enabling agents to track their context, actions, and limitations, and assess their outputs against traceable evidence. Planned studies will investigate verification beyond executable checks and the transfer of these methods across software-engineering tasks. The intended contribution is methodological and empirical knowledge about how far these capabilities can support autonomous development and continued adaptation of software systems from high-level intent, requirements, and constraints.

\end{abstract}


\maketitle

\section{Introduction}

Large language models (LLMs) are changing how artificial intelligence participates in software engineering. Tools initially used for code completion and isolated developer tasks are evolving into agentic systems that plan activities, use tools, and pursue multi-step goals~\cite{wang_survey_2024, sapkota_ai_2026}. This development opens opportunities for greater autonomy across the software development life cycle (SDLC), including requirements, architecture, implementation, and maintenance~\cite{he_llm-based_2025, liu_large_2025}.

Greater capability, however, does not establish that an agent's work is suitable for industrial use. An output may appear reasonable while overlooking an architectural constraint, misinterpreting a requirement, or relying on outdated documentation. Organizations therefore face two connected questions: does the agent have the information needed to perform the task, and how can its actions and conclusions be assessed against that information? Addressing these questions opens a further one: to what extent can agentic systems generate software systems from scratch and evolve them while remaining aligned with the intent they are given?

This PhD research investigates these questions through \textbf{self-awareness} and \textbf{self-verifiability}. Self-awareness is used in an operational sense, building on the notion of self-aware computing systems that learn and reason over models of themselves and their environment~\cite{kounev2017notion}: the capacity of an agentic system to maintain and inspect a representation of its task state, available information, actions, and known limitations. It includes recognizing missing or conflicting evidence, it does not refer to consciousness. Self-verifiability denotes the capacity to make actions and outputs traceable and assess them through an explicit verification process, with escalation to human or specialized-agent review when the evidence is insufficient. These are  capabilities to develop and evaluate. Self-awareness is examined through how well an agent reports what its information does not cover or where sources conflict, and self-verifiability through how far its conclusions are traceable to evidence and how reliably its automated assessment identifies unsupported ones, both compared with expert assessments. Verification here means assessment against identifiable evidence and stated criteria within a defined scope, rather than a proof that all possible errors have been excluded.

The long-term vision is for agentic systems to generate, regenerate, and improve software from explicit intent, expressed through requirements, interfaces, quality attributes, and constraints. In this vision, the enduring engineering assets are the specification of what a system must achieve and the evidence that it does so, its implementation can evolve or be replaced as needs change. Continuous evaluation would assess whether the resulting software remains aligned with that intent as the implementation and its operating conditions change. The thesis pursues this direction through progressively broader industrial studies, beginning with architectural assessment and advancing toward autonomous development and optimization. Its ambition is to establish how far this autonomy can extend, under which conditions, and with what evidence. For software-intensive businesses, this would support informed delegation of engineering work and clearer understanding of the review effort it requires.

\section{Problem Definition and Knowledge Gap}\label{sec:problem}

Industrial integration remains uneven. Our systematic literature review found that mature applications concentrate in activities supported by executable feedback, particularly testing, deployment, and maintenance, while requirements and architectural work remain less explored~\cite{alvanakis_apostolou_assistance_2026}. Existing research reports organizational integration and governance challenges~\cite{hughes_ai_2025}, a continuing need for human oversight~\cite{ferino_walking_2026}, and traceability and reliability concerns in embedded engineering~\cite{sun_agentic_2026}. Our interview study found that production practice reaches only levels 1–3 of a six-level maturity framework, and identified four recurring barriers: context-window constraints, under-performance on proprietary languages and protocols, non-determinism incompatible with qualification standards, and data confidentiality. These are synthesized into two interdependent dimensions of a \textit{capability–deployment verification gap}: \textbf{information asymmetry} and \textbf{qualification absence}, meaning insufficient access to relevant knowledge and insufficient means to establish that agentic outputs are suitable for industrial workflows~\cite{apostolou_agentic_2026}.

\subsection{Information and Operational Awareness}

Relevant knowledge is fragmented across repositories, requirements, architectural descriptions, interface specifications, issue trackers, and organizational guidance. These sources differ in format and granularity, may refer to misaligned versions, and can contradict one another. Their combined volume can exceed an agent's context capacity, while supplying more context does not ensure that relevant details will be used reliably. These information-management difficulties appear in both completed studies~\cite{alvanakis_apostolou_assistance_2026, apostolou_agentic_2026}. As a result, an agent can observe what a system is but not what it should be, and cannot tell what it has not seen.

Recent systems apply retrieval-augmented generation, codebase indexing, and hybrid vector–graph retrieval to testing and dependency analysis~\cite{hariharan_agentic_2025, mavani_codebase_2026}. Such mechanisms help make context available, but the research question extends to how agents establish which information applies, recognize gaps, and connect it to their actions and conclusions. For example, a dependency found in source code may conflict with one architectural document while being permitted by another. The ambiguity, the sources involved, and any decisions made under it should remain traceable so that their implications can be evaluated. This motivates methods for maintaining an inspectable account of what an agent knows, has done, and still needs to resolve.

\subsection{Verification Beyond Executable Feedback}

Compilers, tests, static analysis, and structural testing of agent execution provide useful checks~\cite{kohl_automated_2025}, but some engineering judgments lack a complete executable acceptance criterion. Source-code analysis can identify dependencies between modules, but assessing whether those dependencies conform to the intended architecture requires additional information about permitted interactions and module responsibilities. The challenge is to assess the interpretation as well as the extracted facts.

Reviewer agents are common in the literature~\cite{alvanakis_apostolou_assistance_2026}, yet a second agent may lack the same evidence or repeat the generating agent's assumptions. Reviewers using the same underlying model may also reproduce its errors, so agreement alone is insufficient evidence of correctness. Verification methods must be evaluated for their ability to identify unsupported conclusions and assess decisions made under uncertainty, including the effects of conflicting sources. Human or specialized-agent review may be needed when those uncertainties cannot be resolved.

\subsection{Research Gap}

The objective is to develop and evaluate methodologies for agentic systems that use information as configuration, maintain awareness of their work, and assess its alignment with intent. The research questions addressing this objective are presented in Section~\ref{sec:objectives}.

\section{Research Objectives and Proposed Approach}\label{sec:objectives}

The overall objective of this PhD research is to investigate how agentic systems can become sufficiently informed about the software systems in which they operate and sufficiently verifiable for use across the SDLC. Rather than focusing on one agent architecture or one software-engineering task, the research uses information awareness and self-verifiability as an umbrella for studying the transition from AI assistance toward more autonomous development. The overall research question is: \textit{How can agentic systems become sufficiently information-aware and self-verifiable for use across the SDLC, and how far does this extend achievable autonomy?} It is refined into the following research questions:

\begin{itemize}
    \item \textbf{RQ1:} Which methods enable agentic systems to maintain and use an accurate account of their task state, relevant information, actions, and limitations?
    \item \textbf{RQ2:} How can task descriptions, domain information, and assessment criteria configure a generic agentic approach for effective use across different SDLC activities?
    \item \textbf{RQ3:} How can agentic systems assess their actions and outputs when executable feedback is unavailable or insufficient, and what are the limits of this assessment?
    \item \textbf{RQ4:} To what extent can these methods support autonomous generation, regeneration, and continued optimization of software systems from high-level intent, requirements, and constraints?
\end{itemize}

\begin{figure}[t]
  \centering
  \includegraphics[width=\linewidth]{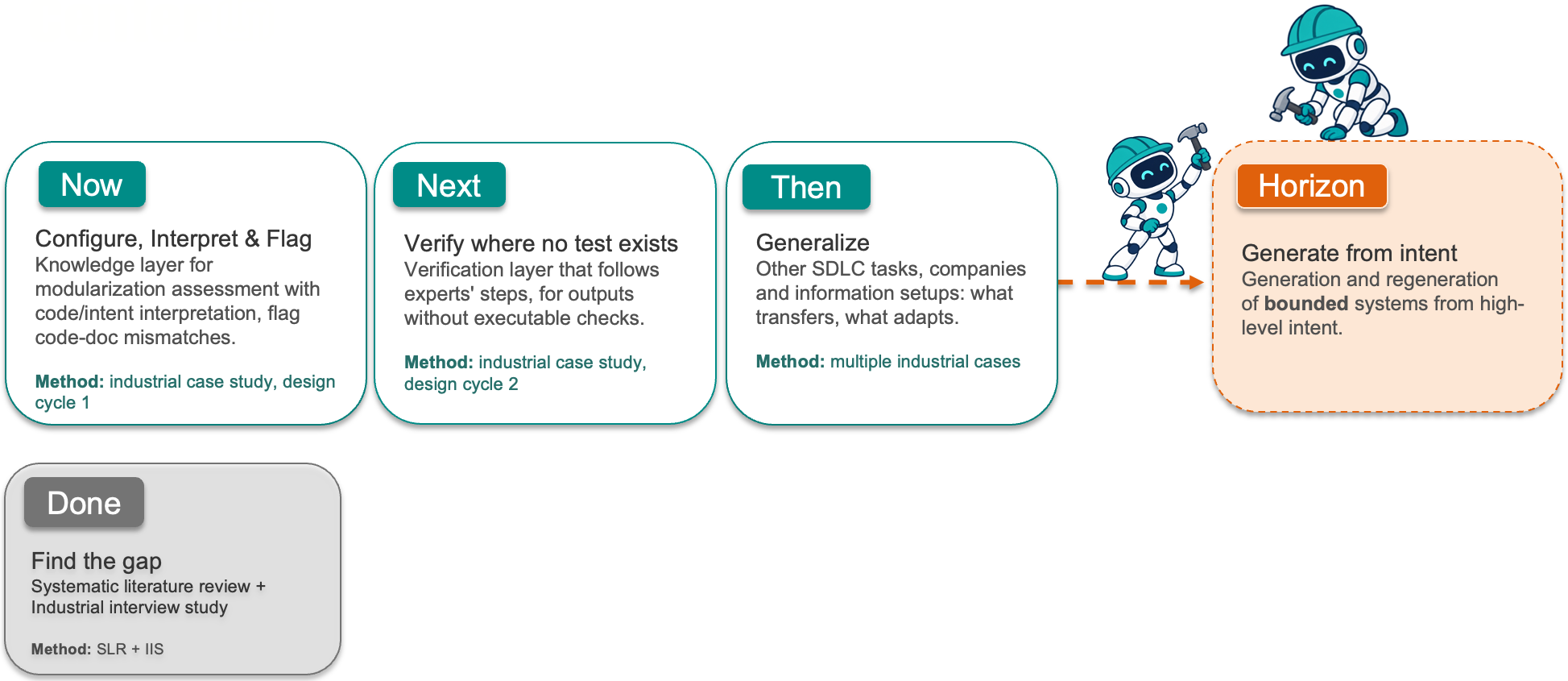} % TODO: replace with the final figure file
  \caption{Research roadmap. Done: systematic literature review and interview study (identifying the gap). Now: industrial case study on modularization assessment (RQ1, RQ2). Next: verification study (RQ3). Then: generalization to further SDLC tasks and companies (RQ1--RQ3). Horizon: generation and regeneration of bounded systems from intent (RQ4).}
  \label{fig:roadmap}
\end{figure}

The first two studies of this PhD research, a \textbf{systematic literature review of 92 primary studies} and an \textbf{interview study with 16 practitioners from 12 companies}, assessed the state of the art, real-world deployment limitations, and existing coping mechanisms~\cite{alvanakis_apostolou_assistance_2026, apostolou_agentic_2026}. They establish the empirical foundation summarized in Section~\ref{sec:problem}. The remaining studies move from characterizing barriers to evaluating methods that address them: RQ1–RQ3 guide their design and assessment, while RQ4 investigates the extent of autonomy these methods enable. Figure~\ref{fig:roadmap} outlines this progression.

\subsection{Research Method and Planned Studies}

The research follows a design science approach, combining empirical investigation with iterative design and industrial evaluation of technical artifacts. The completed studies inform the initial requirements, subsequent evaluations will guide revisions and the selection of further tasks. The intended contribution is a set of methods, the agentic system is the design-science artifact that instantiates these methods and through which they are evaluated. The implementation is at an early stage, and evaluated case-study results are not yet available.

\subsection{Current Industrial Case Study}\label{sec:case}

The ongoing case study involves a Software Center company working with embedded, software-intensive, and safety-regulated systems. It investigates how far an agentic system can assess modularization by combining source code with package definitions, architectural descriptions, and interface specifications. This includes producing modularization metrics using source code as ground truth for implementation facts, and interpreting the results against documented architectural intent.

The system is designed as a generic agentic architecture configured through task descriptions, relevant information, and expected outputs. It decomposes objectives into subtasks and assesses their completion and combined results. It can also develop and use its own disposable tools as needed to support task completion. The current application covers dependency analysis, metric production, discrepancies between code and documentation, and dependency visualization. It provides an initial investigation of RQ1 and RQ2 in engineering work whose principal output is an architectural assessment.

Experts from the company will evaluate both the agent's assessment and the output of its automated evaluation, which reports what is covered, what is missing or conflicting, and which conclusions are supported. The evaluation considers the correctness and coverage of the identified dependencies and discrepancies, the traceability of conclusions to their sources, and the review effort required. The results are compared with deterministic dependency-analysis tools. Such tools extract dependencies reliably but do not interpret them against the architectural intent expressed in documentation, an interpretation that has so far relied on human experts. The position examined is that agents add this interpretation, and that making it traceable and automatically assessable enables automation of work that previously relied on human review. This case provides a first step beyond code generation and testing toward an approach applicable to a wider range of tasks. It also provides the setting for the next study, which investigates verification where executable checks cannot establish the full result.

\subsection{Planned Verification Study}

The next study will investigate an additional verification layer for the assessments produced in Section~\ref{sec:case}, addressing RQ3. It will examine whether agentic verification can assess conclusions against relevant evidence and task criteria, identify unsupported claims, and evaluate decisions affected by incomplete or conflicting information.

The study will also investigate when further information, specialized-agent review, or human judgment is needed. The intended verification layer traces each conclusion to its sources and checks that claims are supported, that relevant constraints were considered, and that missing or conflicting information is made visible. Its detailed design and evaluation procedure will be refined within the study, building on the expert evaluation in Section~\ref{sec:case}.

\subsection{Subsequent Research}

Later studies will bring the two dimensions together: configuring agents with the information needed for a task and evaluating whether their work satisfies its intent. Extending the approach to other SDLC activities will test which methods transfer and which require adaptation, addressing RQ1–RQ3 beyond the initial setting. A method is considered transferable when a new task or setting can be addressed by changing the configuration, that is, the task description, information, and assessment criteria, rather than by redesigning the architecture.

Building on this evidence, RQ4, the exploratory horizon of the thesis, will investigate generation and regeneration of bounded software systems from explicit intent, followed by continued assessment and adaptation. Scope will expand to examine how system size, complexity, and criticality affect the achievable autonomy. This progression connects the initial assessment studies to development and optimization governed by requirements and evidence, testing the broader vision through increasingly demanding cases.

\subsection{Threats to Validity}

Initial evidence comes from one company and domain, which limits generalization. Later studies address this through further tasks and companies. The quality of the available documentation bounds what an agent can interpret, so results may reflect the information setup as well as the method. Confidentiality requirements may restrict the models that can be used, which can affect the results.

\section{Expected Contributions}

The thesis aims to contribute methods for configuring agentic systems through information and for assessing their work beyond executable checks, grounded in the completed empirical studies. Its initial focus on architectural assessment targets SDLC activities that our review found less mature than testing and maintenance~\cite{alvanakis_apostolou_assistance_2026}. Industrial studies will provide evidence about these methods and the conditions under which they enable greater autonomy across the SDLC. This evidence will help organizations decide what engineering work to delegate and how to assess its results, while advancing toward agentic systems that develop and improve software from explicit intent.

\bibliography{icsob-2026}

\end{document}